\documentclass[conference]{IEEEtran}
\IEEEoverridecommandlockouts
\usepackage{cite}
\usepackage{amsmath,amssymb,amsfonts}
\usepackage{graphicx}
\usepackage{textcomp}
\usepackage{xcolor}
\usepackage{booktabs}

\def\BibTeX{{\rm B\kern-.05em{\sc i\kern-.025em b}\kern-.08em
    T\kern-.1667em\lower.7ex\hbox{E}\kern-.125emX}}

\begin{document}

\title{Diagnosing and Correcting Structural Deficiencies in Protein Language Model-Based Mutation Stability Predictions}

\author{
\IEEEauthorblockN{Krish Gopalan\IEEEauthorrefmark{1}}
\IEEEauthorblockA{\textit{Arizona College Prep High School} \\
Chandler, United States of America \\
krishgopalan09@gmail.com}
\and
\IEEEauthorblockN{Sanjay Balaji\IEEEauthorrefmark{1}}
\IEEEauthorblockA{\textit{Arizona College Prep High School} \\
Chandler, United States of America \\
sanjay.balaji7228@gmail.com}
}

\maketitle

{\let\thefootnote\relax\footnotetext{\copyright~2026 IEEE. Personal use of this material is permitted. Permission from IEEE must be obtained for all other uses, in any current or future media, including reprinting/republishing this material for advertising or promotional purposes, creating new collective works, for resale or redistribution to servers or lists, or reuse of any copyrighted component of this work in other works.}}
\let\thefootnote\relax\footnotetext{\IEEEauthorrefmark{1}These authors contributed equally to this work.}

\begin{abstract}
Protein Language Models (pLMs) such as Evolutionary Scale Modeling-2 (ESM-2) have become widely used tools to predict how mutations affect protein stability $\Delta\Delta G$. They are assumed to be uniformly accurate for all mutation types. This assumption is tested by diagnosing and correcting when and why ESM-2's stability predictions fail and what they do not account for. While stratifying prediction error, the structural and chemical framework reveals that charge-changing mutations cause significantly higher amounts of error compared to other mutations ($t=32.3$, $p\approx5.4\times10^{-222}$). Using probes or classification devices on ESM-2 yields 85-95\% of large-error mutations (mutations in the top 20\% of residual) \textit{utilization failures}, meaning that the structural information is present in the model's embeddings but not reflected in its final output score. With this information, we trained a lightweight correction model that uses a combination of ESM-2's raw score along with five structural features, closing 43.5\%, 65.3\%, and 96.5\% of the Spearman, Pearson, and mean-absolute-error gap, respectively, between the raw ESM-2 and a prediction model with full structure awareness. On an independent gene set of 598 Clinical Variants, including gnomAD, the correction model matches the ESM-2 pathogenic/benign separation with $AUC\approx 0.94$. Improving separation between structural subgroups further indicated a weak point of raw ESM-2 (AUC: 0.815 to 0.947). These results indicate that ESM-2 fails to consistently use the structural information that it is already embedded with. Since this detection only uses a lightweight structural features model rather than a whole pipeline, it offers a practical method to gain more effective predictions in settings such as clinical variant interpretations, where sequence models that ignore structure are cheap but less reliable on the types of mutations this model identifies.
\end{abstract}


\section{Introduction}

Protein language models such as ESM-2 have become widely used tools for predicting the effect of amino acid mutations on protein stability and disease pathogenicity \cite{lin2023evolutionary}, while also being heavily used to identify protein function and behavior, protein design, and map protein communication. These models are trained only on sequence data, without direct access to 
three-dimensional protein structure, yet they still achieve surprisingly 
strong performance on stability-prediction benchmarks. This success has 
led to their adoption as a fast, structure-free alternative to physics-based and structure-dependent methods, often with the assumption that they maintain their reliability across mutation types and structural contexts.

However, this assumption has yet to be rigorously tested. While prior work has 
combined pLM embeddings with explicit structural 
features to build more accurate stability predictors 
\cite{blaabjerg2023rasp, strokach2021elaspic2, su2024saprot}, this line of work is centered around 
maximizing predictive accuracy rather than characterizing \emph{when} 
and \emph{why} sequence-only models fail, or whether their failures 
reflect an absence of structural knowledge or a failure to 
apply knowledge the model already possesses.

In this work, we address this gap directly. Rather than proposing 
another stability predictor, we systematically diagnose ESM-2's 
prediction errors, trace them to a specific mechanistic cause within 
the model's own representations, and evaluate whether a lightweight, 
interpretable correction targeting that cause generalizes to real 
disease variants. Our contributions are:

\begin{enumerate}
  \item A statistically validated failure-mode taxonomy showing that 
  ESM-2's largest stability-prediction errors concentrate in buried, 
  charge-changing mutations, independent of secondary structure 
  ($p \approx 5.4\times10^{-222}$).
  \item A layer-wise mechanistic analysis showing that ESM-2 encodes 
  structural properties non-monotonically across its depth, with 
  burial and secondary structure information peaking before the final 
  layer used for scoring, and that 85--95\% of large errors across all 
  structural clusters are \emph{utilization failures} rather than 
  \emph{content failures} --- the model possesses relevant structural 
  information but does not fully translate it into its stability 
  score.
  \item A lightweight structural correction model that closes the 
  majority of the performance gap to a fully structure-aware neural 
  baseline, with the largest gains concentrated precisely in the 
  highest-error cluster identified by our taxonomy.
  \item A clinical validation on ClinVar and gnomAD variants showing 
  that structural correction offers limited benefit in aggregate, 
  where raw ESM-2 already performs strongly via conservation signal, 
  but provides a substantial gain in pathogenic/benign separation 
  within the specific structural regime our taxonomy identifies as 
  ESM-2's weakest point.
\end{enumerate}

\section{Related Work}
Several methods already incorporate protein structure to predict changes in protein stability due to mutations. Some notable methods are listed below:
\begin{itemize}
  \item RaSP~\cite{blaabjerg2023rasp} uses a lightweight neural network derived from Rosetta to predict $\Delta\Delta G$ across proteome-scale mutation sets
  \item ELASPIC2~\cite{strokach2021elaspic2} utilizes contextualized pLM embeddings along with graph-based neural networks, which operate directly on the structural feature graphs to predict mutation effects on both stability and binding affinity
  \item SaProt~\cite{su2024saprot} uses a different approach, folding the structural feature data directly into the model vocabulary. This requires a tokenization scheme rather than adding a structural features module after a sequence-only model.
\end{itemize}
These methods illustrate how using explicit structure improved stability in practice. However, none characterize why a structure-blind pLM like ESM-2 succeeds or fails based on individual mutations.

ThermoMPNN~\cite{dieckhaus2024thermompnn} serves as a structure-aware baseline for comparison. ThermoMPNN is a graph-based neural network built on the ProteinMPNN architecture, which is specifically for $\Delta\Delta G$ predictions using learning on the Tsuboyama et
al.~\cite{tsuboyama2023megascale} mega-scale dataset used in this work.

Prior work has also probed what pLMs encode independent of the stability framework. 

ESM
~\cite{rives2021biological} originally depicted secondary structure and residue-residue contacts as being linearly related to representations in pretrained pLMs. This established that models can capture structural information without actually using structural data or supervision. 

Vig et al.~\cite{vig2021bertology} analyzed attention patterns in said pLMs and found that individual attention heads specialize in tracking specific structural and functional properties, including binding sites and residue-residue contacts.

Both lines of work establish a presence of structural information in pLMs, but neither is connected to \textit{specific downstream prediction failures}. This paper addresses the connection between stability prediction and pLMs using a lightweight correction step validated against real ClinVar.
\section{Methods}
\begin{figure}[t]
\centering
\includegraphics[width=\columnwidth]{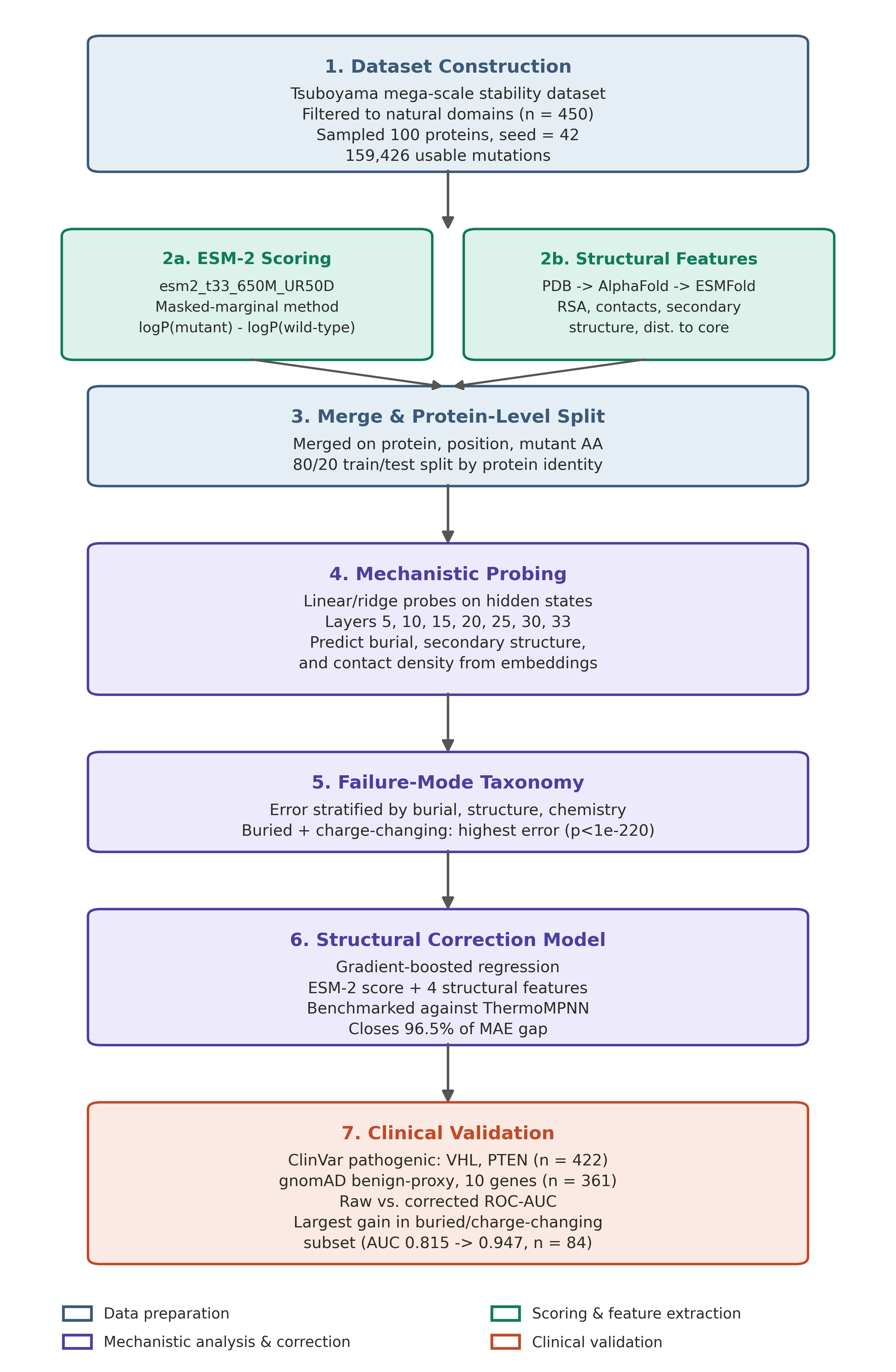}
\caption{Overview of the seven-stage methodology, from dataset 
construction through mechanistic probing, failure-mode taxonomy, 
structural correction, and clinical validation.}
\label{fig:overview}
\end{figure}
\subsection{Dataset}
We used the Tsuboyama et al. Mega-scale experimental analysis of protein folding stability in biology and design dataset, consisting of 1,841,285 thermodynamic folding stability measurements obtained via cDNA display proteolysis of natural and designed proteins. The proteins are assayed using trypsin and chymotrypsin resistance across a denaturation titration. Of these measurements, 776,298 high-quality folding stability measurements cover all single amino acid variants and a selected set of double mutants in 331 natural proteins and 148 designed proteins, each domain 40-72 amino acids long. 

A subset of 607,839 measurements have wild-type $\Delta$G below 4.75 kcal mol$^{-1}$, allowing reliable calculations of mutation-caused stability changes or $\Delta$$\Delta$G. From this subset, we restricted our analysis to natural protein domains and computed $\Delta$$\Delta$G as the difference between each mutant's $\Delta$G and its corresponding wild-type $\Delta$G. We then randomly sampled 100 natural domains (seed = 42) for computational tractability, yielding 159,426 usable mutations after merging with structural annotations.
\begin{table}[b]
\centering
\caption{Dataset composition after filtering and sampling.}
\label{tab:dataset_stats}
\begin{tabular}{lr}
\toprule
Quantity & Count \\
\midrule
Total MegaScale measurements & 1,841,285 \\
High-quality measurements (dataset2) & 776,298 \\
Natural protein domains & 331 \\
Designed protein domains & 148 \\
Sampled proteins (seed = 42) & 100 \\
Usable mutations after sampling & 159,426 \\
Train proteins / mutations & 80 / [128,540] \\
Test proteins / mutations & 20 / 30,886 \\
\bottomrule
\end{tabular}
\end{table}
\subsection{ESM-2 Scoring}
We then generated mutation effect scores using \texttt{esm2\_t33\_650M\_UR50D}, a 650-million-parameter variant of ESM-2 \cite{lin2023evolutionary}, a pLM pretrained on UniRef50, a protein sequence database, with 33 transformer layers. Using the masked-marginal scoring method for each mutation, the wild-type residue at the mutated position was replaced with a mask token, and the model's log-probability distribution over all possible amino acids at that position was calculated.
The predicted effect score of this mutation on protein stability was computed by finding the difference between the log-probability assigned to the mutant amino acid and, alternatively, the log-probability assigned to the wild-type amino acid using the following equation:
\begin{equation}
S_{i} = \log P(x_i = a_{\text{mut}} \mid X_{\setminus i}) - \log P(x_i = a_{\text{wt}} \mid X_{\setminus i})
\end{equation}
where $X_{\setminus i}$ denotes the sequence context with position $i$ 
masked, and $a_{\text{mut}}$ and $a_{\text{wt}}$ denote the mutant and 
wild-type amino acids at position $i$, respectively.
A more negative score indicates greater confidence of destabilization; a more positive score indicates greater confidence of stabilization. We chose this method over wild-type-marginal scoring, in which the true residue remains visible to the model, artificially inflating confidence in wild-type predictions and biasing comparisons.

\subsection{Structural Feature Extraction}
For each of the 100 protein domains, we used a prioritized pipeline to provide a 3D structural model to each of the proteins in order to maximize efficiency and accuracy.
\begin{enumerate}
  \item When available, we used experimentally resolved structures from the Protein Data Bank (PDB). 
  \item For proteins lacking a solved structure, we used AlphaFold DB \cite{varadi2022alphafolddb}, built on the AlphaFold structure-prediction algorithm \cite{jumper2021alphafold} to generate pre-computed, high-accuracy, AI-predicted structures. 
  \item Lastly, if neither resource was able to provide a structural model, ESMFold was used to create a 3D structural model.
\end{enumerate}
 For each mutated residue, we computed features using the Biotite structural bioinformatics library \cite{kunzmann2018biotite}: 
\begin{itemize}
  \item Relative Solvent Accessibility (RSA): A quantification of the fraction of a residue's surface area that is accessible to the solvent when a protein is in its folded state, normalized against that same residue's maximum possible solvent-accessible surface if the protein were to be fully exposed.\cite{shrake1973environment}
  \item Secondary Structure Classification: The local, repeating conformational pattern of the protein backbone at a given residue, classified into discrete categories.\cite{labesse1997psea}
  \item Contact Density: A count of the number of residues whose alpha-carbon (C$\alpha$) atoms fall within a specified distance threshold of the target residue's C$\alpha$ atom in 3D space.
  \item Distance to Hydrophobic Core: The Euclidean Distance in the 3D Structure from the target residue to the nearest residue classified as part of the protein's hydrophobic core.
\end{itemize}
Structural features were successfully computed for 97.6\% of sampled mutations, and the remaining 2.4\% that were unable to generate structural features were excluded to prevent failure or extrapolation.

\subsection{Mechanistic Probing}
To determine whether ESM-2's largest stability errors are caused by a lack of information at a mutation site or if the information is present but not translated into the model's final score, we designed a two-stage diagnostic. Since the masked-marginal score of ESM-2 and the $\Delta$$\Delta$G are on incommensurable scales, we began by fitting an ordinary-least-squares calibration: 
\begin{equation}
    \Delta\Delta G_{\text{pred}} = \beta_1 \cdot \text{score}_{\text{ESM-2}} + \beta_0
\end{equation}
Each mutation was assigned an error based on its residual, how far it falls off from the straight best-fit line relating ESM-2 Score to $\Delta$$\Delta$G:
\begin{equation}
    \text{residual} = \Delta\Delta G_{\text{true}} - \Delta\Delta G_{\text{pred}}
\end{equation}
Only mutations in the top 20\% of the absolute values of residuals were considered in the model, since these are the large-error mutations: mutations where ESM-2's prediction is the furthest from the true value. We then tested the structural properties of each mutation's position, noting whether it is decodable from the hidden state embedding of ESM-2 (layer 33). This required 3 probes, or diagnostic classifiers, to recover the buried/exposed status, three-state secondary protein structure, and local contact density. Given a mutation for which at least two of the three probes returned with corresponding structural properties, the mutation was classified as a utilization failure. This indicates that the structural information was present in the ESM-2 representation but not in the stability score. Conversely, a mutation with fewer than two probes succeeding was a content failure, indicating that the information was not present in the embedding at that layer in any form. 

For the continuous contact-density target, a probe prediction was considered correct if its absolute error fell below the dataset-wide median absolute residual, rather than a threshold computed only from the large-error subset. This was done in order to avoid biasing the threshold to only the harder cases in order to receive a more accurate classification. 

ESM-2 is designed as a stack of 33 layers; the information gets reshaped as it passes through each layer. This means that the same 3 probes can be rerun on any position in the dataset, starting from layer 1 to layer 33. We took advantage of this by re-evaluating the three probes across all 5,537 unique positions using valid structural features at 7 layers (5, 10, 15, 20, 25, 30, and 33). Layer 33 was used for the final model score.

\subsection{Correction Model}
Using ESM-2's masked-marginal score alongside the structural features described in Section III-C, we trained a second-stage regression model to add on top of ESM-2's output and return a corrected prediction of $\Delta\Delta G$. The correction model was confirmed to be a \texttt{HistGradientBoostingRegressor} (scikit-learn)\cite{pedregosa2011sklearn}, trained with values $\text{max\_iter}=200$, $\text{learning\_rate}=0.1$,
$\text{max\_leaf\_nodes}=31$, $\text{min\_samples\_leaf}=20$, and
$\text{random\_state}=42$. All other hyperparameters were left at the scikit-learn defaults. 

This model uses ESM-2's raw masked-marginal score, three continuous structural features (relative solvent accessibility, contact density, and distance to hydrophobic core), and two encoded categorical features (secondary structure and a wild-type-to-mutant chemical transition class), and outputs a corrected $\Delta\Delta G$ prediction.
\begin{equation}
\Delta\Delta G_{\text{corrected}} = f(s_{\text{ESM-2}}, \text{rsa}, c_d, d_{\text{core}}, \text{ss}, \text{ct})
\end{equation}
\begin{align*}
s_{\text{ESM-2}} &= \text{ESM-2 masked-marginal score} \\
\text{rsa} &= \text{relative solvent accessibility} \\
c_d &= \text{contact density} \\
d_{\text{core}} &= \text{distance to hydrophobic core} \\
\text{ss} &= \text{encoded secondary structure} \\
\text{ct} &= \text{encoded chemical-transition class}
\end{align*}
The two categorical features ($\text{ss}$ and $\text{ct}$) were converted to
integers via \texttt{sklearn.preprocessing.OrdinalEncoder}, using an ordered list:
\\
\noindent Secondary Structure:
\begin{itemize}
    \item Helix = 0
    \item Loop = 1
    \item Sheet = 2
\end{itemize}

\noindent Chemical Transition:
\begin{itemize}
    \item Charged to Charged = 0
    \item Charged to Nonpolar = 1
    \item Charged to Polar = 2
    \item Nonpolar to Charged = 3
    \item Nonpolar to Nonpolar = 4
    \item Nonpolar to Polar = 5
    \item Polar to Charged = 6
    \item Polar to Nonpolar = 7
    \item Polar to Polar = 8
\end{itemize}

This made the encoding deterministic and constructable from just the category lists. 

An 80/20 train/test split was run at the protein level, meaning that all mutations were either assigned to a training or testing split, verified by zero overlap between identifiers of both sets.
\subsection{Clinical Validation}
To evaluate whether structural correction generalizes to real disease variants, we constructed a clinical validation dataset combining pathogenic and benign-proxy missense variants. Pathogenic variants from ClinVar \cite{landrum2014clinvar} for two tumor suppressor genes: Von Hippel-Lindau (VHL) and Phosphatase and Tensin Homolog deleted on chromosome ten (PTEN). These variants were limited to missense substitutions classified as either Pathogenic, Likely Pathogenic, or Pathogenic/Likely Pathogenic, yielding 422 unique variants.

Because ClinVar's benign-labeled missense variants for these genes were insufficient for a robust classification (70 for VHL, 18 for PTEN), a benign-proxy set was constructed using common population variants from gnomAD (v4) \cite{chen2024gnomad}, under the standard assumption that missense variants at large population frequency are unlikely to be damaging. Missense variants with allele frequencies above $10^{-4}$ were pooled across ten genes:
\begin{itemize}
  \item VHL: Von Hippel-Lindau
  \item PTEN: Phosphatase and Tensin homolog
  \item MLH1: MutL Homolog 1
  \item TP53: Tumor Protein P53
  \item BRCA1: BReast CAncer gene 1
  \item BRCA2: BReast CAncer gene 2
  \item MSH2: MutS Homolog 2
  \item MSH6: MutS Homolog 6
  \item APC: Adenomatous Polyposis Coli
  \item RB1: RetinoBlastoma 1.
\end{itemize}
This yielded a total of 361 benign-proxy variants. For all variants, wild-type residue identity was cross-validated against canonical UniProt sequences. 25 of these 783 total variants (3.2\%) showed 
isoform-level mismatch and were excluded, yielding 758 aligned 
variants (422 pathogenic, 336 benign-proxy). Of these, 598 (78.9\%) 
had usable structural features; the remaining 160 variants (from APC 
and BRCA2) were excluded because both proteins exceed AlphaFold DB's 
length coverage, yielding a final clinical validation dataset of 598 
variants.

\section{Results}

\subsection{Failure Mode Taxonomy}

\begin{figure}[t]
\centering
\includegraphics[width=\columnwidth]{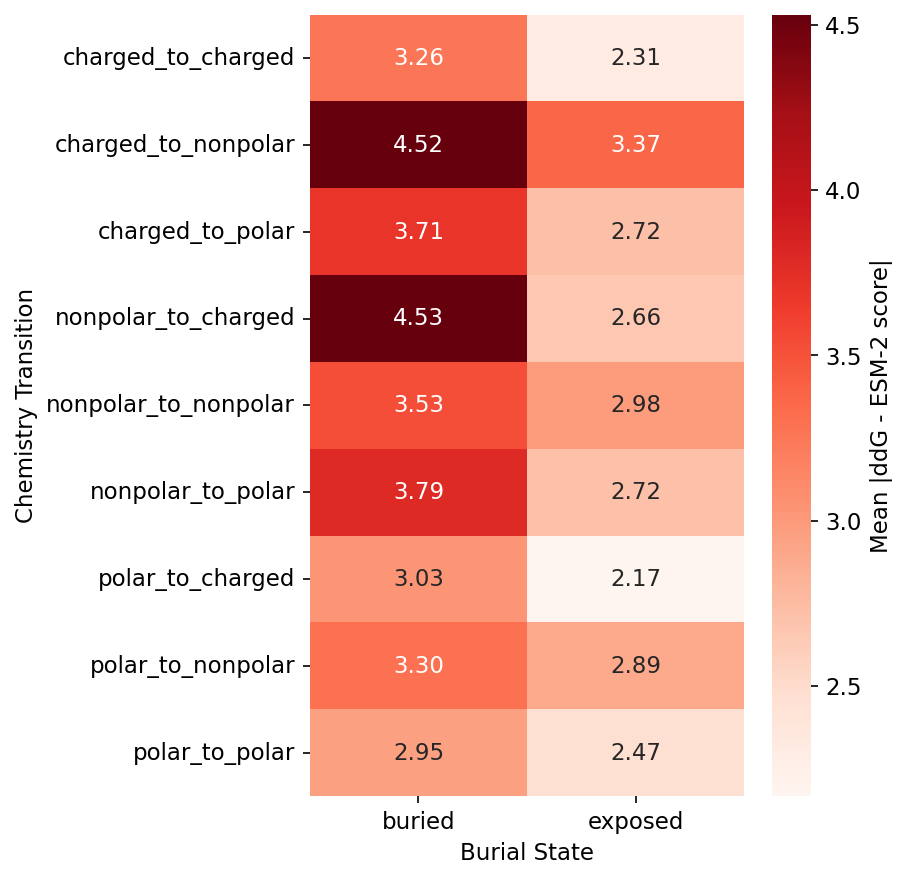}
\caption{Mean absolute error between ESM-2's predicted score and 
experimental $\Delta\Delta G$, stratified by burial state and mutation 
chemistry transition.}
\label{fig:taxonomy}
\end{figure}

Stratifying ESM-2's prediction error by burial state, secondary 
structure, and mutation chemistry transition revealed a clear, 
statistically robust pattern: buried, charge-changing mutations 
(charged$\to$nonpolar and nonpolar$\to$charged) exhibited substantially 
higher error than other buried mutations independent of 
secondary structure type (mean absolute error 4.53 
vs. 3.50). A Welch's t-test showed $t=32.3$ and $p \approx 5.4\times10^{-222}$, showing convincing evidence that ESM-2 makes measurably larger prediction errors on buried, charge-changing mutations compared to others. Fig.~\ref{fig:taxonomy} shows mean error 
across all burial-chemistry combinations, with the two charge-changing 
categories consistently the darkest cells regardless of burial state, representative of the high error. 
This pattern is consistent with the underlying biophysics: burying or 
removing a charged side chain within a hydrophobic core is strongly 
destabilizing, and this effect depends on local three-dimensional 
packing context that a sequence-only model cannot directly observe.

\subsection{Mechanistic Probing Results}

\begin{figure}[t]
\centering
\includegraphics[width=\columnwidth]{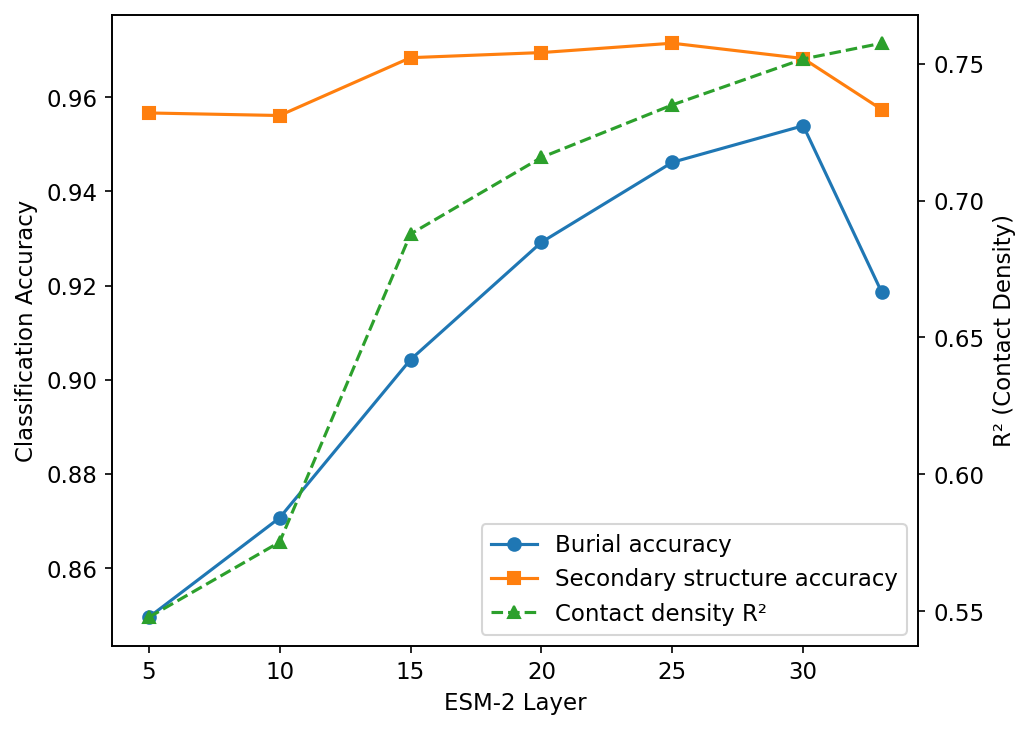}
\caption{Probe performance for burial classification, secondary 
structure classification, and contact density regression across seven 
ESM-2 layers.}
\label{fig:layerwise}
\end{figure}

Linear probes trained on ESM-2's hidden-state embeddings showed that 
structural information is encoded non-monotonically across layers 
(Fig.~\ref{fig:layerwise}). Burial classification accuracy peaked at 0.954 at
layer 30 before declining to 0.919 at layer 33, the layer used 
for the model's final score. Secondary structure classification 
followed a similar pattern, peaking at 0.971 at layer 25 and declining 
to 0.957 at layer 33. Contact density regression was the exception, 
peaking at the final layer ($R^2=0.757$ at layer 33 vs. 0.752 at layer 
30). This indicates that ESM-2's internal representations do not 
uniformly accumulate structural information through to the final 
layer; for two of three structural properties, information present 
in intermediate layers is partially degraded by the time the model 
produces its stability-relevant output.

Cross-referencing probe outcomes against the taxonomy in 
Section~IV-A revealed that the utilization-failure rate, the 
fraction of large-error mutations for which structural properties 
remained decipherable from the embedding despite an inaccurate stability 
score, was approximately constant across structural clusters 
(85-95\%), including within the buried, charge-changing subgroup. 
This indicates that the elevated error observed in this cluster 
reflects a difference in the \emph{severity} of ESM-2's utilization 
failure, not a difference in its \emph{underlying cause}: the model 
consistently possesses structural information it does not fully 
translate into its stability prediction, and this failure mode is 
simply more costly for buried, charge-changing mutations than 
elsewhere.

\subsection{Correction Model Performance}

The structural correction model substantially improved agreement with 
experimental $\Delta\Delta G$ on held-out test proteins relative to 
raw ESM-2 (Table~\ref{tab:correction}), improving Spearman correlation 
from 0.489 to 0.612 and reducing mean absolute error from 3.339 to 
0.600. Benchmarked against ThermoMPNN, a structure-aware neural 
network trained directly on this dataset, the correction model closed 
43.5\% of the Spearman gap, 65.3\% of the Pearson gap, and 96.5\% of 
the MAE gap between raw ESM-2 and a fully structure-aware baseline, 
despite using only five lightweight, interpretable structural 
features rather than a trained structural encoder.

\begin{table}[t]
\centering
\caption{Comparison of raw ESM-2, the structural correction model, and 
ThermoMPNN on held-out test proteins ($n=30{,}726$).}
\label{tab:correction}
\begin{tabular}{lccc}
\toprule
Method & Spearman $r$ & Pearson $r$ & MAE \\
\midrule
Raw ESM-2 & 0.489 & 0.497 & 3.339 \\
Correction model (ours) & 0.612 & 0.672 & 0.600 \\
ThermoMPNN & 0.772 & 0.765 & 0.502 \\
\bottomrule
\end{tabular}
\end{table}
\begin{figure}[!htbp]
\centering
\includegraphics[width=\columnwidth]{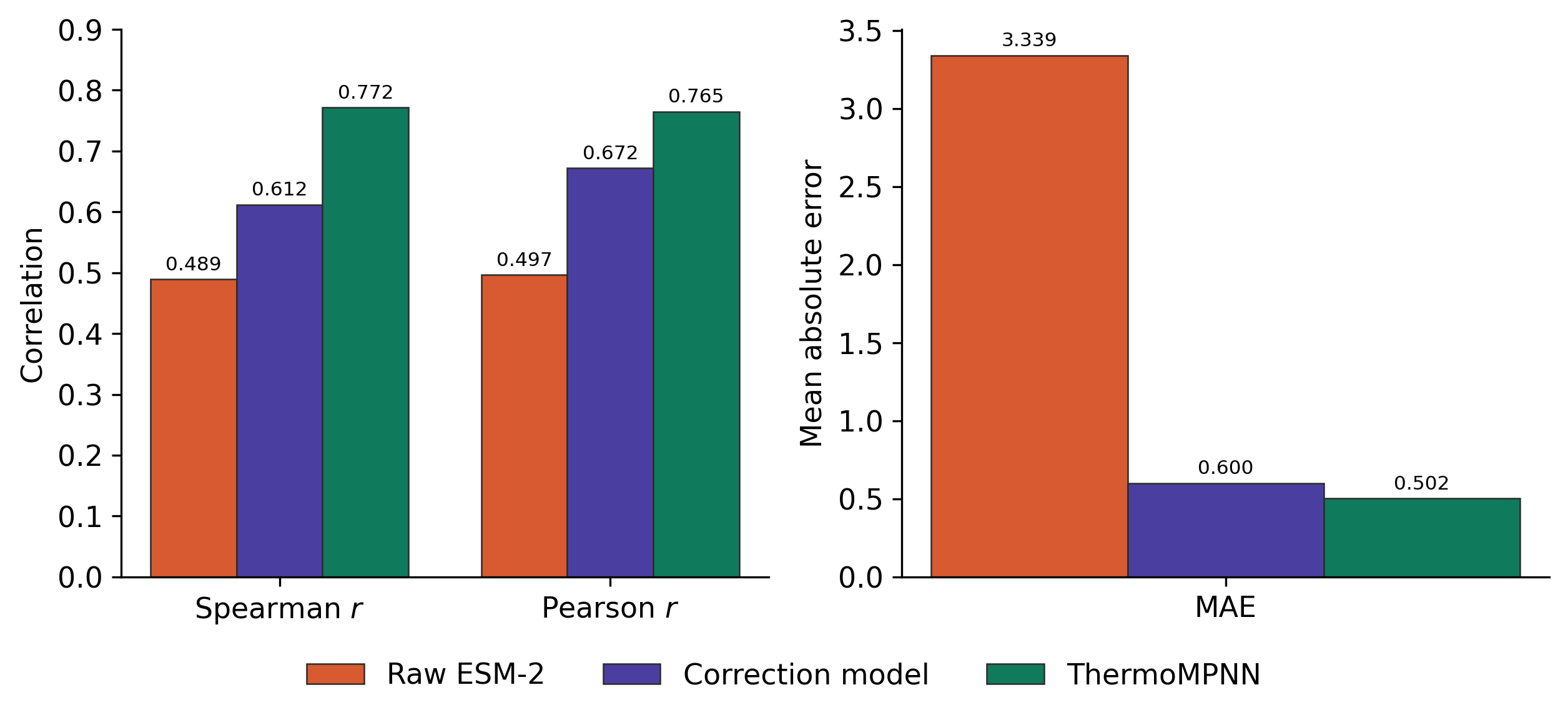}
\caption{Comparison of raw ESM-2, the structural correction model, and 
ThermoMPNN across Spearman correlation, Pearson correlation, and mean 
absolute error on held-out test proteins.}
\label{fig:threeway}
\end{figure}

Permutation importance confirmed that ESM-2's own score remained the 
single most informative input, but structural features contributed 
substantial additional signal: relative solvent accessibility alone 
accounted for roughly one third of the importance of ESM-2's score, 
followed by mutation chemistry, secondary structure, distance to 
core, and contact density. Improvement was concentrated in the 
highest-error cluster identified in Section~IV-A: within buried, 
charge-changing mutations, correction improved Spearman correlation 
from 0.436 to 0.646 and reduced MAE by 84\% (5.127 to 0.840), a 
substantially larger gain than observed across the dataset as a 
whole (Fig.~\ref{fig:scatter}).
\begin{figure}[t]
\centering
\includegraphics[width=\columnwidth]{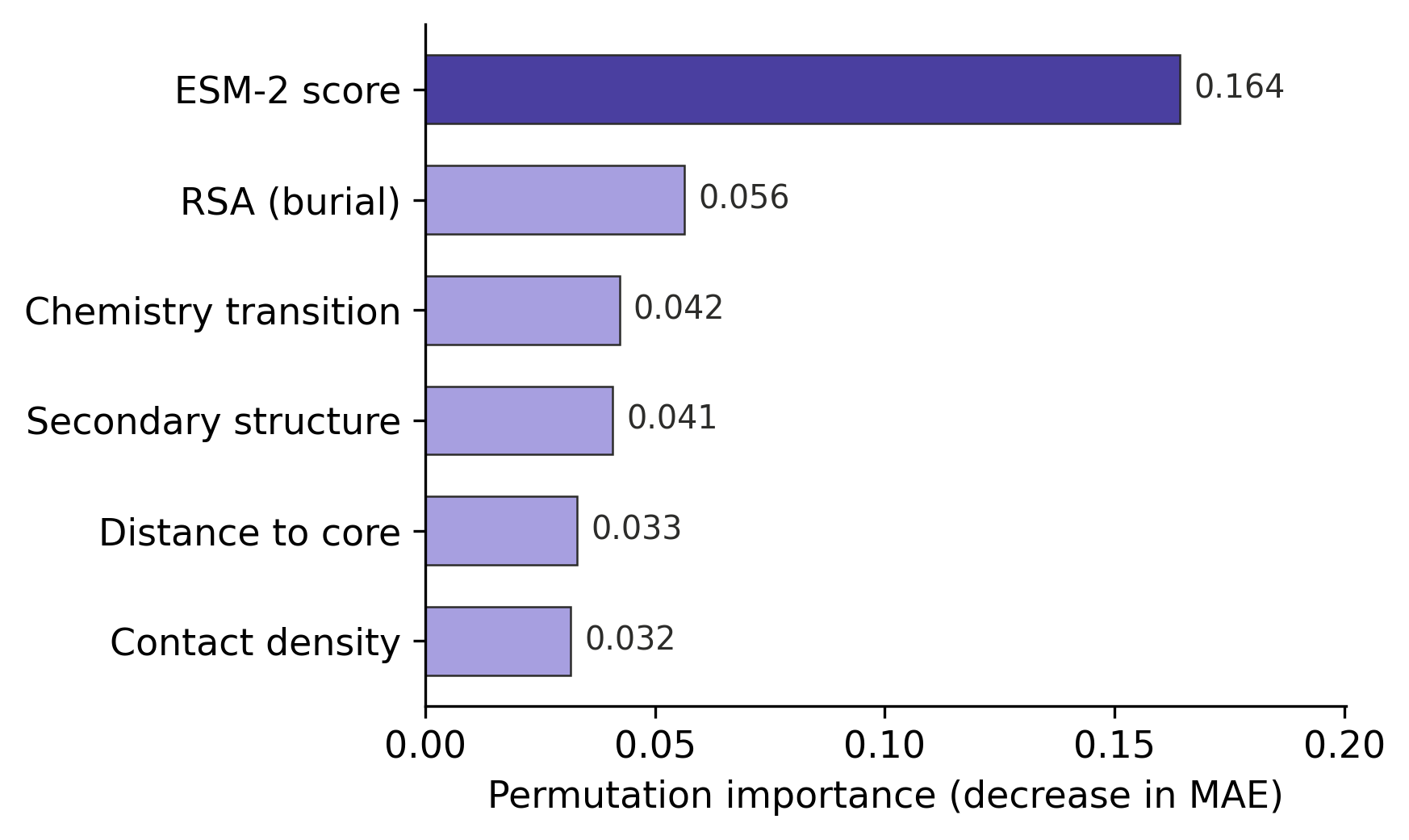}
\caption{Permutation importance of each input feature, measured as 
decrease in mean absolute error when the feature is shuffled.}
\label{fig:importance}
\end{figure}

\begin{figure}[t]
\centering
\includegraphics[width=\columnwidth]{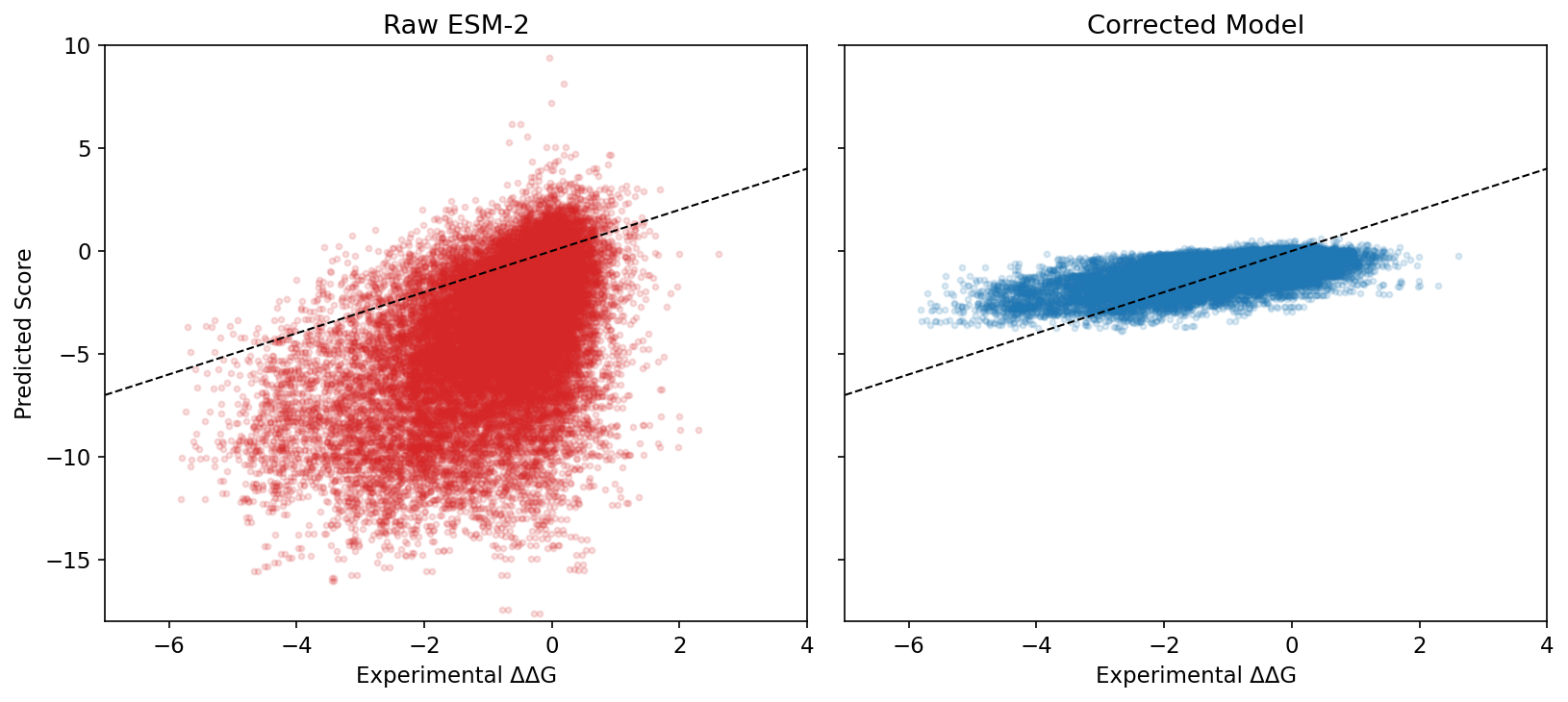}
\caption{Predicted vs. experimental $\Delta\Delta G$ on held-out test 
proteins for raw ESM-2 (left) and the structural correction model 
(right). Dashed line indicates perfect prediction.}
\label{fig:scatter}
\end{figure}

\subsection{Clinical Variant Separation}

\begin{figure}[t]
\centering
\includegraphics[width=\columnwidth]{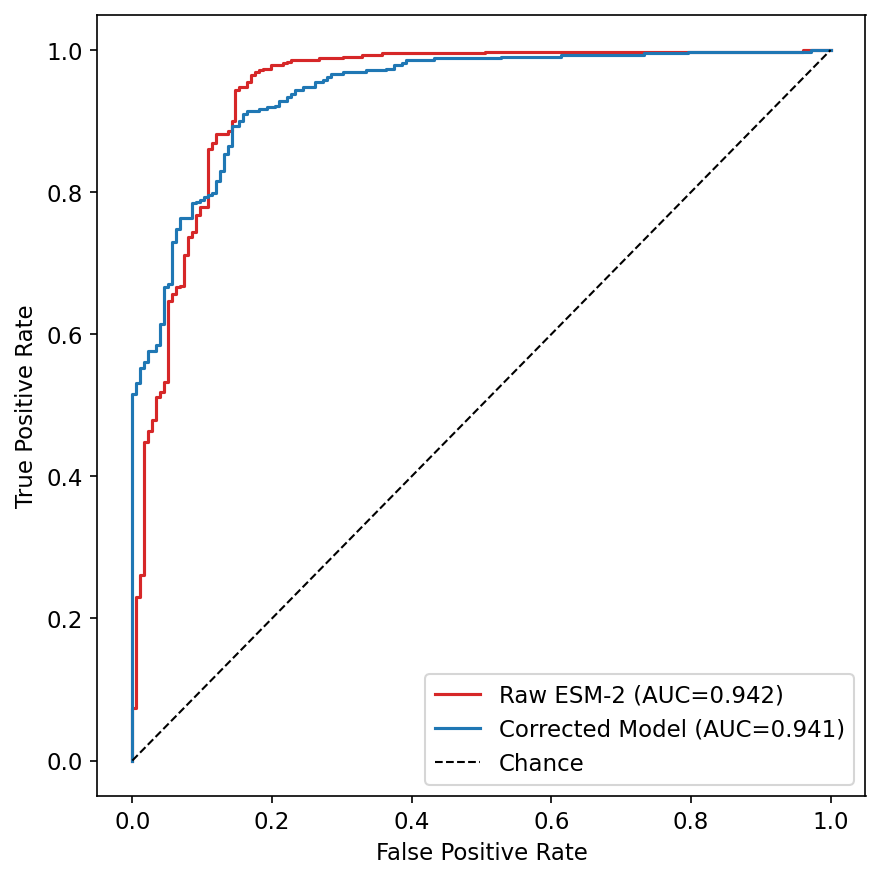}
\caption{ROC curves for pathogenic vs. benign-proxy classification on 
the full clinical validation set ($n=598$), comparing raw ESM-2 and 
the corrected model.}
\label{fig:roc}
\end{figure}

Applying raw ESM-2 and the corrected model to 598 ClinVar/gnomAD 
missense variants with available structural features (VHL and PTEN 
pathogenic variants, benign-proxy variants pooled across ten genes), 
raw ESM-2 alone achieved strong separation between pathogenic and 
benign-proxy variants (AUC = 0.942), and correction did not 
meaningfully change this (AUC = 0.941; Fig.~\ref{fig:roc}). This 
ceiling effect is consistent with ESM-2's evolutionary-conservation 
signal already capturing most of the pathogenicity-relevant variance 
in this task, leaving limited room for structural correction to 
improve aggregate classification. However, within the buried, 
charge-changing subgroup identified in our taxonomy, the corrected 
model showed markedly improved separation (AUC 0.815 $\to$ 0.947). 
This subgroup contained only 84 variants, including 3 benign-proxy 
examples, and this result should therefore be interpreted as 
suggestive evidence consistent with our taxonomy and mechanistic 
findings, rather than a statistically robust standalone result.

\section{Discussion}
Taken together, our results support a specific structural account of 
why ESM-2's stability predictions fail, rather than a generic claim 
that structure "helps." ESM-2's internal representations encode 
burial, secondary structure, and local packing well before its final 
layer (Section~IV-B); for two of these three properties, this 
information becomes measurably less comprehensible by layer 33, the layer 
actually used to produce a stability score. Across nearly every 
structural cluster we examined, 85--95\% of large prediction errors 
are utilization failures, cases where structural information 
remained present in the embedding despite an inaccurate final 
prediction, rather than content failures, where the information 
was genuinely absent. This is consistent with the representational 
decline we observe between layers 25--30 and layer 33: while ESM-2 does have the 
structural knowledge, it fails to fully carry it through to 
the specific layer its scoring function relies on.

Critically, the near-uniform utilization-failure rate across clusters 
indicates that buried, charge-changing mutations are not failed by a 
different mechanism than other mutations; they are failed by the same 
mechanism, more severely. This distinction matters practically: it 
suggests that improving ESM-2's stability predictions does not require 
teaching the model new structural concepts it lacks, but rather 
improving how consistently it applies concepts it already represents 
-a comparatively tractable target for future model design, whether 
through supplementary structural objectives during pretraining or 
lightweight subsequent correction of the kind evaluated here.

Our correction model provides a proof of concept for the second 
approach. Using only five interpretable structural features on top of 
ESM-2's raw score, it closed the majority of the performance gap to 
ThermoMPNN, a fully structure-aware neural network trained end-to-end 
on this dataset, while remaining substantially cheaper to compute and 
easier to interpret through permutation importance. Consistent with our 
mechanistic account, the largest gains concentrated precisely in the 
cluster our taxonomy identified as highest-error, rather than 
improving uniformly across all mutations - correction helped most 
where the underlying utilization failure was most costly.

The clinical validation results reinforce this picture while also 
revealing its boundary. Raw ESM-2 already separates pathogenic from 
benign-proxy ClinVar with high accuracy (AUC = 0.94), most 
plausibly because evolutionary conservation, which ESM-2 captures 
directly through its pretraining objective, is itself strongly 
predictive of pathogenicity independent of stability. Structural 
correction, which targets stability-specific error, accordingly adds 
little to this aggregate task. However, within the specific structural 
regime our classification identifies as ESM-2's weakest point, correction 
produced a substantial gain in separation (AUC 0.815 $\to$ 0.947), 
suggesting that structural correction may offer the most clinical 
value not as a general-purpose pathogenicity filter, but as a targeted 
tool for the specific variant contexts where sequence-based models are 
known to struggle. This finding should be treated as preliminary given 
the small size of the corresponding subgroup, but it is consistent 
across every other result in this study: the value of structural 
information tracks tightly with where the classification predicts ESM-2 to 
be weakest.

\subsection{Future Work}
In the future, a weighted combination of embeddings from layers 25-30 and layer 33 could be used to recover some of the decline observed in higher layers. Additionally, by using a ranked training objective, we can continue to minimize mean absolute error while closing the Spearman gap to ThermoMPNN. Lastly, we could extend our clinical validation to additional disease genes, particularly those with better balanced benign variants, strengthening the generalizability of our clinical findings.

\section{Limitations}
Although the correction model statistically demonstrates improvement over raw ESM-2 across both ClinVar and stability benchmarks, several limitations should be taken into consideration while interpreting the results and how generalizable they may be.
\begin{itemize}
\item \textbf{gnomAD-conservation} - The benign proxy label for gnomAD variants (\S III-F) uses the population allele frequency as evidence converse to pathogenicity. Being an evolution-based model, ESM-2 is trained on evolutionary sequences, more specifically, UniRef50. Any pathogenic/benign separation in Section IV-D reflects this shared signal rather than purely a change in stability.
\item \textbf{Training domain size versus clinical gene size} - The Tsuboyama et al. training domains, appearing in sections III-A through III-E, only contain 40-72 residues. On the other hand, the ten clinical genes in Section III-F range up to thousands of residues, such as BRCA2 with 3,418 residues. The size mismatch limits how well the structural features in small, double-digit residues generalize to multi-domain protein complexes.
\item \textbf{Narrow clinical gene coverage} - Clinical pathogen variants were only fully available for 2 of the 10 genes (VHL and PTEN), 2 other genes have no AlphaFold DB structure (APC, BRCA2), which resulted in 160 of 758 (21.1\%) of variants being excluded from scoring. The Section IV-D separation results are not uniform across all 10 genes and should not be completely generalized. 
\item \textbf{Uneven improvement across metrics} - The correction model's improvement as compared to standard ESM-2 modeling is not uniform. Although Mean Absolute Error improves (raw ESM-2: 3.339, correction model: 0.600, ThermoMPNN: 0.502), Spearman rank correlation improves less significantly (raw
  ESM-2: 0.489, correction model: 0.612, ThermoMPNN: 0.772). This suggests the correction model is more effective at improving prediction magnitude (MAE) than at improving the rank ordering of predictions relative to ThermoMPNN.
\end{itemize}

\section{Conclusion}
Throughout this study, ESM-2's error in predicting mutation-induced protein stability is not a failure due to a lack of structural knowledge, but rather the limitations of its utilization. Structural information such as burial, contact density, or secondary structure is encoded in the model's internal embeddings, which the final stability score is not able to take into account. This is especially costly for buried, charge-changing mutations. By creating a lightweight correction model which uses limited interpretable structural features to close the performance gap with a fully structure-aware predictor. These improvements are concentrated on where the taxonomy predicts ESM-2 to be the weakest. This predictor and pattern can be extended to real ClinVar data with the same structural regime. These findings suggest that improving pLMs for
stability prediction may benefit more from better preserving
and applying the structural knowledge these models already
possess rather than adding new structural knowledge.
\section*{Acknowledgments}
Claude (Anthropic) was used to assist with code development and 
debugging throughout the data processing and analysis pipeline 
(Sections~III-A through III-F), generation of Figs.~1--5, and drafting 
assistance for portions of the manuscript text. All AI-assisted 
content was reviewed, verified, and edited by the authors, who take 
full responsibility for the accuracy and integrity of the work.

\bibliographystyle{IEEEtran}
\bibliography{references}

\end{document}